\documentclass[5p,preprint]{elsarticle}

\usepackage{tabularx}
\usepackage{array}
\usepackage{booktabs}
\usepackage{amsmath, amsfonts, amsthm}
\usepackage{graphicx}
\usepackage{textcomp}
\usepackage{tikz}
\usepackage{pgfplots}
\pgfplotsset{compat=1.18}
\usepackage{mathtools}
\usepackage{algorithm}
\usepackage{algorithmicx}
\usepackage{algpseudocode}
\usepackage{listings}
\usepackage{mathrsfs}
\usepackage{comment}
\usepackage{braket}
\usepackage{macros}
\usepackage{xcolor}
\usepackage{enumerate}
\usepackage{enumitem}
\usepackage{stmaryrd}
\usepackage{placeins}

\newcommand{\meta}{\mathsf{meta}}

\theoremstyle{plain}
\newtheorem{theorem}{Theorem}[section]

\theoremstyle{definition}

\theoremstyle{remark}

\definecolor{codegreen}{rgb}{0,0.6,0}
\definecolor{codegray}{rgb}{0.5,0.5,0.5}
\definecolor{codepurple}{rgb}{0.58,0,0.82}
\definecolor{backcolour}{rgb}{0.95,0.95,0.92}

\lstdefinestyle{mystyle}{
  commentstyle=\color{codegreen},
  keywordstyle=\color{magenta},
  numberstyle=\tiny\color{codegray},
  stringstyle=\color{codepurple},
  basicstyle=\ttfamily\footnotesize,
  breakatwhitespace=false,         
  breaklines=true,                 
  captionpos=b,                    
  keepspaces=true,                 
  numbers=left,                    
  numbersep=5pt,                  
  showspaces=false,                
  showstringspaces=false,
  showtabs=false,                  
  tabsize=2
}

\usepackage[
    lambda,
    advantage,
    operators,
    sets,
    adversary,
    landau,
    probability,
    notions,
    logic,
    ff,
    mm,
    primitives,
    events,
    complexity,
    oracles,
    asymptotics,
    keys
]{cryptocode}

\usepackage{multirow}
\usepackage{siunitx}
\usepackage{xurl}
\usepackage{hyperref}
\hypersetup{
    hidelinks,
    pdfauthor={Marco A. Marques, Charles C. Miers, Feroz Farazi, Marcos A. Simplicio Jr., Fatih Turkmen},
    pdftitle={SACT: Selective Authorization for Cooperative agenTs}
}

\usepackage[nolist]{acronym}

\usepackage{orcidlink}

\begin{acronym}
\acro{A2A}[A2A]{{Agent to Agent}}
\acro{ACK}[ACK]{{Acknowledgement}}
\acro{ACT}[ACT]{{Access Control Token}}
\acro{AGM}[AGM]{{Algebraic Group Model}}
\acro{AOMDL}[AOMDL]{{Another One-More Discrete Logarithm problem}}
\acro{API}[API]{{Application Programming Interface}}
\acro{AS}[AS]{{Authorization Server}}
\acro{ARP}[ARP]{{Address Resolution Protocol}}
\acro{AWS}[AWS]{{Amazon Web Services}}
\acro{CDH}[CDH]{{Computational Diffie-Hellman}}
\acro{CLI}[CLI]{{Command Line Interface}}
\acro{CNM}[CNM]{{Container Network Model}}
\acro{CPU}[CPU]{{Central Process Unit}}
\acro{CSA}[CSA]{{Cloud Security Alliance}}
\acro{CVE}[CVE]{{Common Vulnerabilities and Exposures}}
\acro{DAC}[DAC]{{Discretionary Access Control}}
\acro{DAG}[DAG]{{Directed Acyclic Graph}}
\acro{DDH}[DDH]{{Decisional Diffie–Hellman}}
\acro{DDoS}[DDoS]{{Distributed Denial of Service}}
\acro{DL}[DL]{{Discrete Logarithm}}
\acro{DLP}[DLP]{{Discrete Logarithm Problem}}
\acro{DNS}[DNS]{{Domain Name System}}
\acro{DoS}[DoS]{{Denial of Service}}
\acro{DSS}[DSS]{{Digital Signature Standard}}
\acro{ECDSA}[ECDSA]{{Elliptic Curve Digital Sign Algorithm}}
\acro{EdDSA}[EdDSA]{{Edwards-curve Digital Signature Algorithm}}
\acro{ENISA}[ENISA]{{European Network and Information Security Agency}}
\acro{EUF-CMA}[EUF-CMA]{Existential Unforgeability under Chosen-Message Attack}
\acro{FAPESC}[FAPESC]{Funda\c{c}\~{a}o de Amparo \`{a} Pesquisa e Inova\c{c}\~{a}o do Estado de Santa Catarina}
\acro{FDH}[FDH]{{Full-Domain-Hash}}
\acro{FH}[FH]{{Fukumitsu-Hasegawa}}
\acro{gRPC}[gRPC]{{gRPC Remote Procedure Calls}}
\acro{HDD}[HDD]{{Hard Disk Drive}}
\acro{HMAC}[HMAC]{{Hash-based Message Authentication Code}}
\acro{HTTP}[HTTP]{{Hypertext Transfer Protocol}}
\acro{IaaS}[IaaS]{{Infrastructure-as-a-Service}}
\acro{IAM}[IAM]{{Identity and Access Management}}
\acro{IBS}[IBS]{{Identity-Based Signature}}
\acro{IEEE}[IEEE]{{Institute of Electrical and Electronics Engineers}}
\acro{IDS}[IDS]{{Intrusion Detection System}}
\acro{ICMP}[ICMP]{{Internet Control Message Protocol}}
\acro{IPC}[IPC]{{Interprocess Communication}}
\acro{IPS}[IPS]{{Intrusion Prevention System}}
\acro{IoT}[IoT]{{Internet of Things}}
\acro{IDP}[IdP]{{Identity Provider}}
\acro{IETF}[IETF]{{Internet Engineering Task Force}}
\acro{IP}[IP]{{Internet Protocol}}
\acro{IRI}[IRI]{{Internationalized Resource Identifiers}}
\acro{JCS}[JCS]{{JSON Canonicalization Scheme}}
\acro{JOSE}[JOSE]{{JSON Object Signing and Encryption}}
\acro{JSON}[JSON]{{JavaScript Object Notation}}
\acro{JSON-LD}[JSON-LD]{{JavaScript Object Notation for Linked Data}}
\acro{JWS}[JWS]{{JSON Web Signature}}
\acro{JWP}[JWP]{{JSON Web Proof}}
\acro{JWT}[JWT]{{JSON Web Token}}
\acro{SACT}[SACT]{{Selective Authorization for Cooperative agenTs}}
\acro{JWT-LD}[JWT-LD]{{JSON Web Token for Linked Data}}
\acro{KVM}[KVM]{{Kernel-based Virtual Machine}}
\acro{KGC}[KGC]{{Key Generation Center}}
\acro{LABP2D}[LabP2D]{Labotat\'{o}rio de Processamento Paralelo e Distribu\'{i}do}
\acro{LLM}[LLM]{{Large Language Model}}
\acro{LSVID}[LSVID]{{Lightweight SPIFFE Verifiable Identity Document}}
\acro{LTS}[LTS]{{Long Term Support}}
\acro{LXC}[LXC]{{Linux Containers}}
\acro{LXD}[LXD]{{Linux Container Hypervisor}}
\acro{MAC}[MAC]{{Media Access Control}}
\acro{MCP}[MCP]{{Model Context Protocol}}
\acro{MDP}[MDP]{{Merkle Disclosure Proof}}
\acro{MITM}[MitM]{{Man-in-the-Middle}}
\acro{mTLS}[mTLS]{{Mutual Transport Layer Security}}
\acro{MV}[MV]{{m\'{a}quina virtual}}
\acrodefplural{MV}[MVs]{{m\'{a}quinas virtuais}}
\acro{NAT}[NAT]{{Network Address Translation}}
\acro{NIC}[NIC]{{Network Interface Controller}}
\acro{NIST}[NIST]{{National Institute of Standards and Technology}}
\acro{NVD}[NVD]{{National Vulnerability Database}}
\acro{OCI}[OCI]{{Open Container Initiative}}
\acro{OMDL}[OMDL]{{One-More Discrete Logarithm problem}}
\acro{OS}[OS]{{operating system}}
\acro{PaaS}[PaaS]{{Platform-as-a-Service}}
\acro{PKI}[PKI]{Public Key Infrastructure}
\acro{PoC}[PoC]{Proof of Concept}
\acro{PoP}[PoP]{Proof of Possession}
\acro{PSS}[PSS]{Probabilistic Signature Scheme}
\acro{PPT}[PPT]{Probabilistic Polynomial-Time}
\acro{PRM}[PRM]{Protected Resource Metadata}
\acro{RAM}[RAM]{{Random Access Memory}}
\acro{RBAC}[RBAC]{{Role Based Access Control}}
\acro{RDF}[RDF]{{Resource Description Framework}}
\acro{ROM}[ROM]{{Random Oracle Model}}
\acro{REST}[REST]{{Representational State Transfer}}
\acro{RL}[RL]{{Revocation List}}
\acro{SaaS}[SaaS]{{Software-as-a-Service}}
\acro{SAS}[SAS]{{Sequential Aggregation Signature}}
\acro{SchoCo}[SchoCo]{{Schnorr Concatenation}}
\acro{SD-JWT}[SD-JWT]{{Selective Disclosure JWT}}
\acro{SDN}[SDN]{{Software Defined Networks}}
\acro{SELinux}[SELinux]{{Security-Enhanced Linux}}
\acro{SLA}[SLA]{{Service Level Agreement}}
\acro{SMACK}[SMACK]{{Simple Mandatory Access Control Kernel}}
\acro{SPIFFE}[SPIFFE]{{Secure Production Identity Framework For Everyone}}
\acro{STP}[STP]{{Spanning Tree Protocol}}
\acro{SVID}[SVID]{{SPIFFE Verifiable Identity Document}}
\acro{TCP}[TCP]{{Transmission Control Protocol}}
\acro{TTP}[TTP]{{Trusted Third Party}}
\acro{URI}[URI]{{Uniform Resource Identifier}}
\acro{vEth}[vEth]{{Virtual Ethernet}}
\acro{VLAN}[VLAN]{{Virtual LAN}}
\acro{VM}[VM]{{virtual machine}}
\acro{VMM}[VMM]{{Virtual Machine Manager}}
\acro{VNI}[VNI]{{Virtual Network Interface}}
\acro{VPN}[VPN]{{Virtual Private Network}}
\acro{VXLAN}[VXLAN]{{Virtual Extensible LAN}}
\acro{VTEP}[VTEP]{{VXLAN Tunnel Endpoint}}
\acro{WIMSE}[WIMSE]{{Workload Identity in Multi System Environment}}
\acro{ZKP}[ZKP]{{Zero Knowledge Proof}}

\end{acronym}

\def\BibTeX{{\rm B\kern-.05em{\sc i\kern-.025em b}\kern-.08em
T\kern-.1667em\lower.7ex\hbox{E}\kern-.125emX}}

\begin{document}

\let\oldtexttt\texttt
\renewcommand{\texttt}[1]{\oldtexttt{\footnotesize #1}}

\begin{frontmatter}

\title{SACT: Selective Authorization for Cooperative agenTs}

\author[ug,usp]{Marco A. Marques\corref{cor1}}
\ead{m.a.marques@rug.nl}

\author[udesc]{Charles C. Miers}
\ead{charles.miers@udesc.br}

\author[cambridge]{Feroz Farazi}
\ead{msff2@cam.ac.uk}

\author[usp]{Marcos A. Simplicio Jr.}
\ead{mjunior@larc.usp.br}

\author[ug]{Fatih Turkmen}
\ead{f.turkmen@rug.nl}

\cortext[cor1]{Corresponding author}

\affiliation[ug]{
  organization={University of Groningen},
  city={Groningen},
  country={The Netherlands}
}

\affiliation[usp]{
  organization={Universidade de São Paulo},
  city={São Paulo},
  state={São Paulo},
  country={Brazil}
}

\affiliation[udesc]{
  organization={Universidade do Estado de Santa Catarina},
  city={Joinville},
  state={Santa Catarina},
  country={Brazil}
}

\affiliation[cambridge]{
  organization={University of Cambridge},
  city={Cambridge},
  country={United Kingdom}
}

\begin{abstract}
Multi-step agentic workflows may require authorization to evolve as participants restrict permissions and incorporate information produced at runtime.
Such evolution should remain verifiable without repeated issuer interaction, while supporting selective disclosure of authorization information.
This paper presents Selective Authorization for Cooperative agenTs (SACT), an issuer-rooted token construction combining locally authenticated extensions with selective presentation of committed authorization states.
Extensions are authenticated through identity-bound signatures or bearer continuation material.
Verifier-defined policies validate request-specific permission lineages, ensuring that each exercised permission can be traced through consecutive states to an issuer-authorized grant without expanding its authority.
This allows unrelated permissions to remain undisclosed throughout the derivation, subject to mandatory contextual and policy requirements.
We analyze the resulting security guarantees and evaluate a Go implementation against Biscuit, \ac{AS}-reissued JWTs, and Delegate SD-JWT.
For a root containing 128 permissions, a selective SACT Identity presentation occupies 2.8~kB, compared with 9.6~kB for Biscuit and 10.0~kB for the evaluated flat Delegate SD-JWT profile.
The benefits extend to multi-state derivations but diminish as disclosure increases, with trade-offs in validation latency.
Integration with AppWorld demonstrates runtime-derived delegation under both authentication modes, while separate root-only experiments across 147 tasks preserve authorized executions and reject 193 out-of-scope request mutations.
\end{abstract}

\end{frontmatter}

\section{Introduction}\label{sec:introduction}

In multi-step delegated workflows, authorization may need to evolve as participants execute different stages of a task and produce information that informs subsequent authorization decisions.
At the same time, the resource server or its authorization component (the verifier) may need only selected portions of the authorization information accumulated throughout the workflow.
This creates a challenge: enabling authorization tokens to be extended across participants while preserving verifiable evidence of their origin and successive extensions without unnecessarily disclosing unrelated information from those states.

Emerging ecosystems such as \ac{MCP}~\cite{mcp2025} and \ac{A2A}~\cite{A2AProtocol2025} make this challenge increasingly relevant by connecting models, tools, services, and agents across multi-step executions~\cite{south2025position,saga:2026}.
One established approach is to obtain updated authorization material from a trusted~\ac{AS}~\cite{south2025position,lagutin2019oauthdelegation}.
Such reissuance can omit unrelated permissions but requires issuer interaction at each transition.
Although an \ac{AS} or logging service can correlate the tokens, a verifier may need access to external records or introspection to establish their relationships.
Alternatively, authorization can evolve locally through mechanisms that allow holders to cryptographically derive, disclose, or attenuate credentials without further issuer involvement.

Mechanisms such as Macaroons~\cite{macaroons:2014} and Biscuit~\cite{biscuit-crypto:2024} support authenticated offline attenuation, including restrictions informed by runtime context, but retain accumulated caveats or signed blocks in the credential presented to the verifier.
This may expose authorization information unrelated to the request and increase the size of the presented credential as restrictions accumulate.
Selective disclosure mechanisms~\cite{sonnino-coconut:2019,flamini-selective-disclosure:2024} allow credentials to reveal only selected information, but do not, by themselves, support local authorization extension.
Delegate SD-JWT~\cite{delegate-sd-jwt:2026} combines offline delegation with selective disclosure through chains of signed credentials.

This paper introduces \ac{SACT}, a token construction that combines local delegation with selective disclosure using Merkle commitments.
In \ac{SACT}, authorization evolves through a sequence of states, each containing permissions and contextual information.
The initial state is authenticated by the \ac{AS}, while subsequent extensions are cryptographically authenticated, allowing holders to disclose the selected entries according to verifier requirements.
For each request, the verifier validates a \emph{permission lineage}: a continuous sequence of authenticated permissions from an \ac{AS}-approved root permission to the permission authorizing the request, with each successor preserving or restricting its predecessor's authority.
Extensions are authenticated either using trusted principal keys or through bearer continuation, in which the token carries the cryptographic material needed for its next extension.

The novelty of \ac{SACT} lies in its separation of authenticated authorization evolution from the selective disclosure of individual authorization entries across evolving states of authorization.
Each derived state is represented by a Merkle commitment authenticated within an issuer-rooted derivation path, allowing the holder to construct request-specific presentations without reissuing the original authorization.
Unlike append-only attenuation mechanisms that retain earlier authorization blocks in the presented credential, \ac{SACT} permits unnecessary information to remain undisclosed across derived states, provided that the disclosed evidence satisfies the verifier-defined authorization policy.
\ac{SACT} further differs from signed selective disclosure credential chains through its use of per-state Merkle commitments and support for both identity-bound and bearer extensions.
This combination enables locally authenticated authorization evolution with selective presentation of committed state information. 
The verifier then checks the presented evidence and applies its own authorization policies to determine whether the requested operation is permitted.

\begin{itemize}

\item We introduce \ac{SACT}, a token construction that cryptographically binds locally derived authorization states to an issuer-authenticated origin through an ordered derivation path and per-state Merkle commitments.

\item We define complete and selective presentation profiles that authenticate disclosed state entries while allowing unnecessary information to remain hidden, subject to the evidence requirements of verifier-defined authorization policies.

\item We support two authentication modes for extensions: identity-bound extensions authenticated by designated principals using their signing keys, and bearer extensions authenticated using SchoCo~\cite{schoco:2025}-based continuation material. We analyze the cryptographic integrity guarantees and security limitations of both modes.

\item We implement \ac{SACT} in Go and evaluate authorization evolution, presentation size, disclosure scaling, and verification costs against relevant baselines. AppWorld experiments demonstrate runtime-derived delegation and test authorization enforcement across 147 tasks and 193 application-accepted out-of-scope request mutations.
\end{itemize}

The remainder of the paper is organized as follows.
Section~\ref{sec:motivation} introduces the reference agentic workflow, motivates the problem, and derives the design requirements, while Section~\ref{sec:related-works} reviews related authorization, delegation, and selective disclosure mechanisms.
Section~\ref{sec:definitions} defines the authorization model and cryptographic assumptions, and Section~\ref{sec:architecture} presents the construction.
Section~\ref{sec:formal-security} analyzes its security guarantees and limitations, Sections~\ref{sec:implementation} and~\ref{sec:evaluation} describe the implementation and evaluation, and Section~\ref{sec:conclusion} concludes.

\section{Motivation and Design Requirements}\label{sec:motivation}

Agentic systems are increasingly moving authorization beyond the traditional interaction between a resource owner, an \ac{AS}, and a resource provider~\cite{mcp2025,A2AProtocol2025,prakash-aip:2026}.
A task whose authorization once needed a single token may now require multiple different (but related) authorization sets distributed among several agents, tools, and services.
These participants may themselves generate context, intermediate results, or constraints that affect later authorization decisions.
As a result, those decisions may depend not only on the authority being exercised, but also on how the relevant inputs and results were produced and disclosed~\cite{prakash-aip:2026,saga:2026}.

\subsection{Motivating Workflow}
\label{subsec:reference-scenario}

Consider an AI-assisted code maintenance workflow in which an orchestrator coordinates specialized agents using external tools and APIs~\cite{wang2024llmagents,tao2024magis,githubCopilotSubagents}.
The task involves investigation, patch preparation, validation, and release.
An orchestrator delegates maintenance under an initial grant permitting access to private repository R and publication of artifacts in project P.
During execution, the maintenance agent may discover sensitive findings and produce artifact $A42$, whose identifier was unknown at issuance.
After the required checks succeed, the orchestrator delegates release authority restricted to publishing $A42$.
The publishing tool must verify this authorization, although most of the initial grant is unrelated to the release operation.

\begin{figure*}[t]
    \centering
    \includegraphics[width=\textwidth]{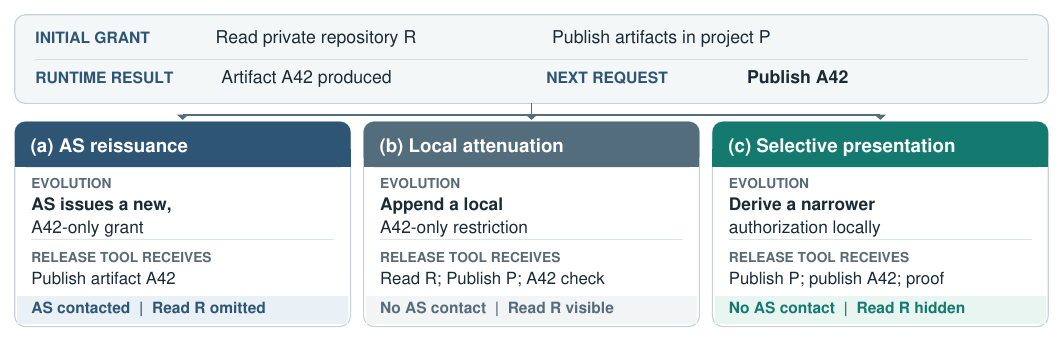}
    \caption{Three alternative approaches to authorization evolution following a runtime-produced result. (a) The \ac{AS} issues a new restricted authorization. (b) Local attenuation preserves accumulated authorization information in the presented credential. (c) Local extension with selective presentation allows unrelated entries of the initial grant to remain undisclosed to the verifier.}
    \label{fig:authorization-evolution}
\end{figure*}

Figure~\ref{fig:authorization-evolution} illustrates three approaches to evolving authorization in this scenario.
With \ac{AS} reissuance (Figure~\ref{fig:authorization-evolution}a), the \ac{AS} issues a new token whenever authorization needs to change.
This limits disclosure but requires renewed issuer interaction, while relationships with earlier grants may depend on issuer records or introspection.

With local attenuation (Figure~\ref{fig:authorization-evolution}b), the holder derives a restricted token by appending a constraint related to $A42$ without contacting the \ac{AS}.
Mechanisms such as Macaroons and Biscuit preserve authenticated derivation but retain earlier authorization information in the presented token, including the unrelated permission to read R.

With local extension and selective presentation (Figure~\ref{fig:authorization-evolution}c), the holder derives a specific authorization related to $A42$ without contacting the \ac{AS}.
The verifier checks that the permission authorizing the request can be traced back to the initial grant through authenticated permissions that preserve or restrict authority, while unrelated permissions remain undisclosed, including in successor states.

\subsection{Design Requirements}
\label{subsec:design-goals}

The approaches discussed above highlight the need for an authorization mechanism that supports local evolution while preserving verifiable derivation and controlling the disclosure of authorization information.
We identify the following design requirements:

\begin{itemize}
    \item \textbf{Cryptographic binding.}
    Each derived authorization should remain cryptographically bound to its issuer-approved origin, its authenticated predecessor, and the relevant information incorporated during its derivation.

    \item \textbf{Offline extensibility.}
    Deriving a new authorization from an existing one should not require contacting the \ac{AS}.
    
    \item \textbf{Local verification.}
    A verifier should be able to validate a presented authorization and its evolution without contacting the \ac{AS}.
    
    \item \textbf{Selective presentation.} A holder should be able to disclose only the authenticated permissions and supporting information needed for a verifier's decision.
        
    \item \textbf{Flexible extension authentication.}
    The mechanism should support extensions authenticated either by a designated principal's signing key or by cryptographic material carried in the token.
\end{itemize}

\begin{table}[t]
\centering
\caption{Mapping of SACT design requirements to supporting mechanisms and manuscript sections.}
\label{tab:requirements_evidence}
\footnotesize
\setlength{\tabcolsep}{3pt}
\renewcommand{\arraystretch}{1.15}
\begin{tabularx}{\columnwidth}{@{}
    p{0.23\columnwidth}
    X
    p{0.19\columnwidth}@{}}
\toprule
\textbf{Requirement} &
\textbf{Mechanism} &
\textbf{Reference} \\
\midrule
Cryptographic binding &
Issuer signature, derivation authentication,
and state commitments &
Thms.~6.1--6.3 \\

Offline extensibility &
Identity-bound signatures or SchoCo
continuation &
Secs.~5.2, 8.2 \\

Local verification &
Derivation validation and verifier-defined
authorization policies &
Secs.~5.3, 7.1 \\

Selective presentation &
Salted Merkle openings and optional
multiproofs &
Secs.~5.3, 8.3 \\

Flexible extension authentication &
Identity-bound and bearer modes &
Secs.~6.2, 8.4 \\
\bottomrule
\end{tabularx}
\end{table}

These requirements are interdependent rather than independent properties. In particular, selective presentation is constrained by the evidence required for sound authorization decisions: the verifier must authenticate the derivation, validate a continuous permission lineage, and enforce mandatory contextual conditions.
Thus, \ac{SACT} separates cryptographic authentication from authorization-policy evaluation while allowing unrelated permissions to remain undisclosed. 
Table~\ref{tab:requirements_evidence} summarizes the mechanisms and evidence supporting each requirement.

\section{Related Work}\label{sec:related-works}

Prior work addresses different aspects of delegated authorization, including credential evolution, selective disclosure, and enforcement in agentic systems.
Existing approaches differ in how these capabilities are combined, particularly in how authorization changes are authenticated and how information is disclosed to verifiers.

\subsection{Delegated and Extensible Authorization}

Macaroons~\cite{macaroons:2014} support decentralized attenuation through chained HMAC caveats.
Holders can append restrictions without contacting the issuer, and verifiers check the accumulated caveats under a symmetric-key trust model.
The presented credential retains the caveat chain rather than allowing individual caveats to be selectively omitted.

Biscuit~\cite{biscuit-crypto:2024} supports offline attenuation through an append-only sequence of signed blocks.
Holders can append facts, rules, and checks evaluated by a Datalog authorizer, while ephemeral successor keys authenticate the derivation without further issuer interaction.
Biscuit also supports externally signed third-party blocks, allowing information from other authorities to be incorporated into the token.
Previously accumulated authorization blocks remain in the credential presented to the verifier.

UCAN~\cite{ucan:2025} supports decentralized authorization through chains of signed capability delegations.
Each delegation identifies the authority granted to a principal, and subsequent delegations can attenuate that authority without contacting the original issuer.
Verifiers establish authorization through the corresponding delegation proofs and capability policies.
UCAN supports selecting relevant delegation proofs but does not natively provide selective disclosure of individual claims within a signed delegation.

Attenuating Authorization Tokens (AATs)~\cite{aat:2026}, proposed in an IETF Internet-Draft, support offline delegation through chains of signed JWTs.
Each token specifies permitted tools and argument constraints, while subsequent tokens must preserve or narrow the authority granted by their predecessors.
Verifiers authenticate the delegation chain and enforce these restrictions without contacting the original issuer.
The proposal does not specify selective disclosure of individual authorization claims.

WAVE~\cite{andersen-WAVE:2019} uses cryptographically protected attestations to support transitive delegation through an authorization graph.
Verifiers can validate authorization proofs assembled from paths of attestations, while an external storage layer supports their discovery.
WAVE protects permissions during storage and discovery through encrypted attestations, with privacy goals distinct from selective disclosure of entries within \ac{SACT} authorization states.

OAuth Token Exchange~\cite{rfc8693} provides an \ac{AS}-mediated alternative, in which new tokens are issued for delegated or otherwise transformed authorizations.
Delegation history can be represented through nested actor claims, but obtaining successor tokens requires interaction with the \ac{AS}, rather than holder-side derivation.

\subsection{Selective Presentation and Verifiable Authorization}

A complementary line of research focuses on selective disclosure in authenticated credentials.
Flamini et al.~\cite{flamini-selective-disclosure:2024} survey approaches based on commitments and \ac{ZKP}, while Coconut~\cite{sonnino-coconut:2019} supports selective attribute revelation and unlinkable credential presentations.
SD-JWT~\cite{sd-jwt-rfc9901:2025} allows holders to reveal selected claims from an issuer-signed JWT using salted disclosures bound to digests in the signed payload.
These approaches address information minimization and privacy, but do not themselves define local authorization evolution.

Delegate SD-JWT~\cite{delegate-sd-jwt:2026}, currently an IETF Internet-Draft, supports offline delegation through a chain of SD-JWTs, with each extension authenticated using the key identified by the preceding credential's \texttt{cnf} claim.
Claims can be selectively disclosed across delegation steps, including omission of earlier disclosures when the chain uses \texttt{issuer\_jwt\_hash} instead of \texttt{sd\_hash}.
Verifiers authenticate the delegation chain, while the interpretation and enforcement of authorization restrictions remain application-policy decisions.

Cryptographically Verifiable Authorization (CVA)~\cite{llambi-cva:2026} uses \ac{ZKP} to establish that a request satisfies an authorization policy without revealing private authorization attributes.
Its evaluated model focuses on a single agent--gateway interaction rather than authorization evolution across delegated workflows.

\begin{table*}[t]
\centering
\caption{Comparison of authorization evolution, selective disclosure, and extension authentication mechanisms.}
\label{tab:authorization-comparison}
\scriptsize
\renewcommand{\arraystretch}{1.2}
\setlength{\tabcolsep}{3pt}

\begin{tabularx}{\textwidth}{
    >{\raggedright\arraybackslash}p{0.29\textwidth}
    *{5}{>{\centering\arraybackslash}X}
}
\toprule
\textbf{Property}
& \textbf{Biscuit}
& \textbf{UCAN}
& \shortstack{\textbf{JWT}\\\textbf{(AS-reissued)}}
& \shortstack{\textbf{Delegate}\\\textbf{SD-JWT}}
& \textbf{\ac{SACT}} \\
\midrule

Offline authorization extension
& Yes & Yes & No & Yes & Yes \\

Offline verification of extensions
& Yes & Yes & N/A & Yes & Yes \\

Runtime-dependent authorization extension
& Yes & Yes & Yes (AS-mediated) & Yes & Yes \\

Per-entry selective disclosure
& No & No & No & Yes & Yes \\

Selective disclosure across derived states
& No
& Conditional\textsuperscript{a}
& No
& Yes\textsuperscript{b}
& Yes\textsuperscript{b} \\

Principal-bound extension
& No\textsuperscript{c}
& Yes
& N/A
& Yes
& Yes \\

Bearer extension
& Yes & No & No & No & Yes \\

Verifier-enforced attenuation
& Yes
& Yes
& Conditional\textsuperscript{d}
& Conditional
& Conditional \\

Cryptographic commitment structure
& \shortstack{Signed\\blocks}
& \shortstack{Signed\\delegation\\chains}
& \shortstack{Signed\\claims}
& \shortstack{Signed claim\\digests}
& \shortstack{Per-state\\Merkle trees} \\

Extension authentication
& \shortstack{Ephemeral\\successor keys}
& \shortstack{Delegator\\signing keys}
& \shortstack{AS\\signature}
& \shortstack{Delegator\\signing keys}
& \shortstack{Principal signatures\\or SchoCo} \\

Runtime delegation evaluated in this paper
& \shortstack{Not\\evaluated}
& \shortstack{Not\\evaluated}
& \shortstack{Not\\evaluated}
& \shortstack{Not\\evaluated}
& Yes \\

\bottomrule
\end{tabularx}

\vspace{1mm}
\begin{minipage}{\textwidth}
\scriptsize
\raggedright

\textsuperscript{a}
UCAN supports selection of relevant delegation proofs, but not selective disclosure of individual claims within signed delegations.

\par\noindent
\textsuperscript{b}
Both mechanisms support selective disclosure across derived credentials or states.
In \ac{SACT}, the verifier validates a continuous permission lineage and mandatory contextual conditions across applicable states, with all authority-defining restrictions included in each disclosed permission.
Unrelated permissions may remain hidden, but policies requiring global attenuation or state-wide validity may require additional evidence, including complete state disclosure.

\par\noindent
\textsuperscript{c}
Biscuit authenticates extensions using ephemeral keys without requiring an externally authenticated principal identity.

\par\noindent
\textsuperscript{d}
JWT reissuance allows the \ac{AS} to enforce attenuation; the verifier validates the reissued token rather than a locally derived transition.

\par\noindent
Principal-bound extensions use a designated principal's signing key, while bearer extensions use token-held cryptographic material, implemented through SchoCo in \ac{SACT}.

\par\noindent
``Conditional'' denotes dependence on authorization policies, credential structure, or additional evidence.
``Not evaluated'' indicates that runtime delegation was not experimentally evaluated for that mechanism.
N/A indicates that local extension is unsupported; AS-issued JWTs remain verifiable offline.

\end{minipage}
\end{table*}

Table~\ref{tab:authorization-comparison} compares these capabilities across representative authorization mechanisms.
Both \ac{SACT} and Delegate SD-JWT support authenticated offline delegation with selective disclosure.
\ac{SACT} combines per-state commitments with request-specific permission-lineage validation, enabling unrelated permissions to remain undisclosed throughout the derivation without requiring global attenuation of successor states.

\subsection{Authorization and Enforcement in Agentic Systems}

South et al.~\cite{south2025position} examine authenticated and auditable delegation to AI agents using established identity and authorization infrastructure.
Their proposal emphasizes establishing on whose behalf an agent acts and which authority it can exercise across services.

Prakash~\cite{prakash-aip:2026} proposes the Agent Identity Protocol (AIP) for verifiable delegation across \ac{MCP} and \ac{A2A} workflows.
AIP uses JWTs for single-hop interactions and Biscuit tokens for offline multi-hop delegation, with verification of delegation scope and provenance.
Its protocol bindings support authorization enforcement across agent and tool interactions, without providing native selective disclosure of individual authorization claims.

SAGA~\cite{saga:2026} provides an evaluated architecture for governing communication among agents.
A central Provider maintains agent information and user-defined contact policies and distributes one-time keys when communication is authorized.
Agents subsequently derive shared key material and use access control tokens without involving the Provider in every message, while establishing new relationships and renewing tokens remain Provider-mediated.

CapChain~\cite{choong-capchain:2026} addresses authorization and provenance for multi-agent systems operating over shared state.
Its capability tokens constrain operations on state fields, while a Merkle-based provenance chain authenticates updates and a capability-aware reducer enforces the restrictions.
Child capabilities can narrow their parent's authority, but their authentication tags are recomputed by the trusted issuer, so delegation remains issuer-mediated.

Odersky et al.~\cite{odersky-tracked-capabilities:2026} propose a capability-safe programming environment in which agents generate code subject to statically tracked resource and effect permissions.
This approach constrains unauthorized operations and information flows within the execution environment rather than through transferable authorization credentials.

\section{Definitions and Cryptographic Assumptions}
\label{sec:definitions}

\ac{SACT} separates authorization information from the cryptographic evidence used to authenticate its evolution and selective disclosure.
This section defines the authorization model and the underlying cryptographic assumptions.

\subsection{Authorization States and Derivation}
\label{subsec:authorization-states}

Authorization evolves through an ordered sequence of states \(S_0,\ldots,S_k\), where \(S_0\) is approved by the \ac{AS} and subsequent states are derived by token holders.
At depth \(i\) in this sequence, the authorization state \(S_i\) contains permissions and contextual information relevant to authorization decisions
\[
S_i=(\perm_i,\ctx_i),
\]
where \(\perm_i\) denotes permissions and \(\ctx_i\) denotes contextual information.
Deriving a successor state from its predecessor is called an \emph{extension}.
In the motivating workflow (Figure~\ref{fig:authorization-evolution}), \(S_0\) permits reading repository $R$ and publishing artifacts in project $P$, while \(S_1\) includes a derived permission restricted to publishing artifact $A42$.

For commitment and selective presentation, each permission in \(\perm_i\) and contextual item in \(\ctx_i\) is encoded as a labeled entry.
Each entry has a unique canonical label assigned by the authorization profile, which identifies its meaning and whether it represents a permission or contextual information.
After canonical ordering, the \(j\)-th entry of \(S_i\) is represented as
\(
(\mathit{label}_{i,j},\mathit{value}_{i,j}),
\)
where the value contains the associated data.
This representation enables commitments that bind individual entries to their state and position, supporting selective presentation.

Each permission entry is an independent positive grant containing all restrictions that determine its authority, and its evaluation must not depend on undisclosed entries.
The attenuation relation \(p_i\preceq_V p_{i-1}\), defined by verifier \(V\), requires every request permitted by \(p_i\) to also be permitted by \(p_{i-1}\) and may impose additional policy constraints.
Thus, a successor permission may preserve or restrict its predecessor's authority, but cannot expand it.

For a request \(r\) at depth \(k\), authorization requires a permission lineage \(p_0,\ldots,p_k\), comprising one authenticated permission from each consecutive state.
The initial permission must belong to the \ac{AS}-authenticated root, each successor must satisfy the attenuation relation with its predecessor, and the final permission must authorize \(r\).
The same authenticated intermediate permission must satisfy both adjacent comparisons.
Permissions outside this lineage need not be disclosed or satisfy the attenuation relation.
Contextual information may evolve during the workflow but cannot expand the authority established by the permission lineage.
Contextual claims required by the verifier must be disclosed and validated at each applicable state, including their relevant provenance.

\ac{SACT} authenticates the derivation and disclosed entries, while verifier-defined policies enforce authorization.
The transition predicate \(\mathcal{R}_V\) checks attenuation between selected permissions in adjacent authenticated state views, while \(\mathcal{U}_V\) checks the final permission and applicable contextual conditions against the concrete request.

\subsection{Encoding and Cryptographic Primitives}
\label{subsec:crypto-primitives}

We assume a deterministic canonical serialization function \(\mathsf{ser}\) that maps well-formed protocol objects to bit strings and is injective over its domain.
It fixes the ordering of state entries and the encoding of their values.

Let \(\lambda\) denote both the length of hash output and disclosure salts, in bits.
We use a hash function
\(
H:\{0,1\}^*\to\{0,1\}^{\lambda}
\)
with explicit domain separation.
Each type of hash computation uses a fixed, distinct domain tag and unambiguous input serialization.
In particular, \(\mathsf{dom}_{\mathrm{SD}}\) and \(\mathsf{dom}_{\mathrm{node}}\) denote distinct tags for Merkle leaf and internal-node hashes, respectively.
Binding relies on collision and second-preimage resistance of \(H\).
Hiding of undisclosed values assumes independently sampled secret salts and models the hash construction as a random oracle.

\ac{SACT} supports two modes of (authenticated) extensions.
In the \emph{identity-bound mode}, extensions are signed by designated principals using their trusted signing keys.
In the \emph{bearer mode}, the token itself carries the cryptographic material needed to authenticate its next extension, so possession of the token conveys continuation authority.

For identity-bound extensions, let
\[
\Sigma=(\mathsf{Gen},\mathsf{Sign},\mathsf{Verify})
\]
denote a digital signature scheme assumed to satisfy \acl{EUF-CMA} (EUF-CMA) security~\cite{goldwasser1988digital}.
Bearer extensions use SchoCo, a Schnorr-based half-aggregate signature scheme for sequential token extension.
Its aggregate authenticates an ordered sequence of messages, while its terminal response scalar allows the holder to authenticate the next message without the issuer's signing key.
We rely on its CK-SAEUF-CMA security in the \ac{ROM}, established through a reduction to Schnorr's EUF-CMA security~\cite{schoco:2025}.

\section{Architecture}
\label{sec:architecture}

\ac{SACT} represents authorization as an issuer-rooted sequence of independently committed states.
Each extension appends a new state cryptographically bound to the derivation, while selective presentation allows verifiers to authenticate individual entries without receiving the complete states.
Both continuation modes share this structure but differ in how extensions are authenticated.

\subsection{Token Structure}
\label{subsec:token-structure}

To authenticate authorization evolution without revealing complete states, \ac{SACT} separates the derivation path from the information used for selective disclosure.
The token contains an authenticated sequence of state commitments, allowing holders to selectively disclose entries according to verifier requirements.

A unique identifier \(tid_0\) is assigned at issuance and reused throughout the derivation.
To authenticate entries of each authorization state \(S_i\) while binding them to the same derivation, \ac{SACT} computes a randomized commitment
\[
c_i\leftarrow\mathsf{CommitState}(tid_0,i,S_i).
\]
The commitment also binds the state to its derivation position and allows individual entries to be verified without revealing the complete state.
Its construction using salted Merkle trees is detailed in Section~\ref{subsec:presentation-validation}.

A state commitment alone does not authenticate the extension that introduced it.
For this purpose, each commitment is included in a derivation node
\[
n_i=(i,c_i,q_i,\ell_i,\meta_i),
\]
where \(i\) is the derivation depth, \(c_i\) is the state commitment, \(q_i\) is the authenticated entry count, \(\ell_i\) retains authentication evidence for the preceding derivation, and \(\meta_i\) contains authenticated protocol metadata.
In identity-bound mode, \(\meta_i\) identifies the principal authorized to authenticate the next extension.
In bearer mode, no principal designation is required, as extension authority follows possession of the token's SchoCo authentication material.
For the root node, \(\ell_0=\bot\), indicating the absence of a predecessor.

The nodes form an ordered derivation path
\[
P_k=(n_0,\ldots,n_k),
\]
where \(n_0\) represents the initial authorization authenticated by the \ac{AS} and each subsequent node represents an extension.
Accordingly, a \ac{SACT} token is represented abstractly as
\[
T_k=(\mathsf{hdr},P_k,\alpha_k),
\]
where \(\mathsf{hdr}\) denotes authenticated token-wide parameters, including the authentication mode and \(tid_0\), and \(\alpha_k\) authenticates the final derivation prefix.

For \(i>0\), \(\ell_i\) retains an authentication link from the preceding prefix \(P_{i-1}\), whereas \(\alpha_i\) authenticates the current prefix \(P_i\).
In identity-bound mode, this link is the predecessor's signature, while in bearer mode it is the predecessor's SchoCo commitment point.
The latter uses \(\alpha_i\) to denote the reconstructed SchoCo aggregate. In the serialized token, previous commitment points are stored in \((\ell_1,\ldots,\ell_i)\), while the final authentication field contains only \((R_{i+1},s_{i+1})\).

Constructing selective presentations requires auxiliary opening material \(O_k\), comprising available state entries, disclosure salts, and Merkle authentication evidence.
A presentation combines \(T_k\) with selected openings from \(O_k\), allowing the verifier to authenticate the disclosed entries.
When delegating to independent holders, the necessary opening material can be transferred without revealing unrelated entries.
The construction does not prescribe this transfer protocol, and its costs are not evaluated in this work.

\subsection{Issuance and Extension}
\label{subsec:issuance-extension}

To authenticate the derivation path up to depth \(i\), \ac{SACT} defines a canonical message
\[
m_i=\mathsf{ser}(\mathsf{hdr},P_i),
\]
which encodes the ordered state commitments, authentication links, and protocol metadata.

At issuance, the \ac{AS} computes \(c_0\), constructs the root node \(n_0\), and initializes the path \(P_0=(n_0)\).
To extend the token, a holder constructs a new state \(S_{i+1}\), computes its commitment \(c_{i+1}\), and appends a node \(n_{i+1}\) containing authentication evidence for the preceding derivation.
The resulting derivation path is authenticated according to the selected mode.

\paragraph{Identity-bound mode}
The preceding node's authenticated metadata identifies the principal authorized to authenticate the next extension.
The verifier obtains the corresponding verification key through trusted identity infrastructure.

For \(i>0\), the designated principal signs the new derivation path:
\[
\alpha_i=\mathsf{Sign}(sk_i,m_i),
\]
where \(sk_i\) is the principal's signing key.
Let \(vk_i\) denote the corresponding trusted verification key.
The verifier accepts the signature only if
\[
\mathsf{Verify}(vk_i,m_i,\alpha_i)=1.
\]

The \ac{AS} similarly signs the initial message \(m_0\), producing \(\alpha_0\).
In this mode, the same signature serves as the current token's authentication material and as the predecessor authentication link in the next node:
\[
\ell_{i+1}=\alpha_i.
\]

\paragraph{Bearer mode}
In bearer mode, possession of a valid token is sufficient to authenticate its next extension, without requiring a principal-specific signing key.
To achieve this, \ac{SACT} uses SchoCo~\cite{schoco:2025}, a Schnorr-based sequential aggregate signature scheme.
The \ac{AS} authenticates the initial message, and each subsequent holder can extend the aggregate using authentication material from its predecessor, without knowing the issuer's signing key.

A SchoCo aggregate signature over \(n\) ordered messages has the form
\[
\widetilde{\sigma}_n=((R_1,\ldots,R_n),s_n),
\]
where \(R_1,\ldots,R_n\) are Schnorr commitment points and \(s_n\) is the terminal scalar used to authenticate the next message.
Thus, the signature both authenticates the existing message sequence and provides the material needed for its extension.

In \ac{SACT}, the aggregate authenticating \(m_0,\ldots,m_i\) is denoted by \(\alpha_i=\widetilde{\sigma}_{i+1}\).
It is reconstructed from the token's authentication links and terminal material, as detailed in~\ref{subsec:schoco-primitive}.
To extend the token, the holder uses \(s_{i+1}\) to authenticate \(m_{i+1}\), producing the updated aggregate \(\alpha_{i+1}\).
The successor node's \(\ell_{i+1}\) retains the predecessor's terminal commitment point, allowing the verifier to check the corresponding authentication link.
The verifier validates the aggregate using the \ac{AS}'s public key, without requiring an identity lookup for subsequent holders.

\subsection{Presentation and Validation}
\label{subsec:presentation-validation}

We instantiate \(\mathsf{CommitState}\) using a salted Merkle tree over the canonical entries of \(S_i\).
For each entry, the node creator samples an independent salt
\(
\rho_{i,j}\leftarrow\{0,1\}^{\lambda}
\)
and computes the hash of the leaf node
\[
h_{i,j}
=
H\left(
\mathsf{dom}_{\mathsf{SD}}
\parallel
\mathsf{ser}\left(
tid_0,
i,
j,
\mathit{label}_{i,j},
\rho_{i,j},
\mathit{value}_{i,j}
\right)
\right).
\]
Here, \(i\) denotes the derivation depth and \(j\in\{1,\ldots,q_i\}\) the entry's canonical position.
The leaf hashes form a deterministic Merkle tree whose root defines the state commitment:
\[
c_i=\mathsf{MerkleRoot}(h_{i,1},\ldots,h_{i,q_i}).
\]

Each internal node is computed from its ordered child hashes \(h_L\) and \(h_R\) as
\[
H\left(
\mathsf{dom}_{\mathsf{node}}
\parallel
\mathsf{ser}(h_L,h_R)
\right),
\]
using a domain tag distinct from that of leaf hashes.
At levels with an odd number of nodes, the final hash is duplicated.
Each authenticated token node binds both \(c_i\) and the entry count \(q_i\), allowing the verifier to check openings against their positions and the canonical tree structure.

A presentation combines \(T_k\) with state evidence under one of two profiles.
A \emph{complete presentation} reveals all entries and salts of a state in canonical order, allowing the verifier to check their labels and reconstruct \(c_i\).
A \emph{selective presentation} reveals only selected entries and salts, together with Merkle inclusion proofs that authenticate them against \(c_i\).
Both profiles authenticate disclosed information against the same state commitment.

Validation first authenticates the derivation according to the selected mode.
In identity-bound mode, the verifier checks the \ac{AS}-authenticated root and each extension's authentication material \(\alpha_i\) against \(m_i\), using the trusted verification key designated by the predecessor node's authenticated metadata.
In bearer mode, it verifies the SchoCo aggregate and its predecessor links.
Since the identity designations are authenticated protocol metadata, they do not require Merkle openings.

The verifier then checks the presented entries against their corresponding state commitments.
For each state, these openings define a verified view \(\widehat{S}_i\), alongside the authenticated entry count and protocol metadata from the corresponding node.
All disclosed entries must satisfy the applicable structural and encoding requirements.

To authorize a request, the verifier must establish a continuous permission lineage across the authenticated states, as defined in Section~\ref{subsec:authorization-states}.
\ac{SACT} employs two predicates in the process: the transition predicate \(\mathcal{R}_V\) checks attenuation between the selected permissions of consecutive states and \(\mathcal{U}_V\) checks whether the final permission authorizes the request.
The same authenticated permission must be used in both adjacent comparisons at each intermediate state.
Required contextual claims must also be disclosed and validated according to the verifier's policy, including their relevant provenance.

Only the permissions belonging to the selected lineage need to be disclosed.
Each disclosed permission includes all restrictions determining its authority, while unrelated permissions may remain hidden in any state.
Unrelated, well-formed permissions do not affect the authorization decision, even if they cannot establish a valid lineage.
In contrast, malformed disclosed entries or missing required evidence cause rejection.
Thus, successful authorization does not establish the validity of undisclosed permissions or require global attenuation of successor states.

\section{Security Analysis}
\label{sec:formal-security}

This section establishes the threat model and analyzes the integrity and conditional confidentiality guarantees of \ac{SACT}, their relationship to authorization policies, and limitations concerning revocation, replay, and compromise.

\subsection{Threat Model and Security Goals}
\label{subsec:security-model}

We consider a \ac{PPT} adversary that can obtain honestly issued tokens, request honest extensions to adversarially chosen states, modify protocol messages, and corrupt token holders.
The \ac{AS} remains uncompromised and serves as the trust anchor.
In identity-bound mode, identity-to-key bindings are assumed authentic, and signing keys of uncompromised principals remain secret.
Extensions authenticated by compromised principals are not considered forgeries.
In bearer mode, possession of a valid token authorizes further extensions, which are likewise not considered forgeries.

We also consider a curious verifier that receives valid tokens and presentations but cannot access undisclosed entries or their salts held by honest holders.
Under the salted-commitment hiding assumption, confidentiality is limited to the contents of undisclosed entries.
Authenticated metadata, entry counts, disclosed positions and labels, proof structure, repeated presentations, and application behavior may reveal additional information.
This protection does not extend to holders possessing the opening material or guarantee anonymity, unlinkability, or zero-knowledge policy evaluation.

Under this model, \ac{SACT} targets two integrity properties.
\emph{Derivation authenticity} requires accepted tokens to originate from an \ac{AS}-authenticated authorization and preserve the authentication of subsequent extensions according to the selected mode.
\emph{Presentation binding} requires every accepted state entry to verify against the commitment authenticated in its corresponding node.
Neither property establishes whether a request is authorized, as this depends on verifier-defined policies, including \(\mathcal{R}_V\), \(\mathcal{U}_V\), and required contextual checks.
Commitment-layer hiding provides a separate, conditional confidentiality property.

\subsection{Derivation Authenticity}
\label{subsec:derivation-authenticity}

The central question is whether an accepted derivation contains an extension that was neither authenticated by an honest holder nor enabled by capabilities available to the adversary.
We formalize this distinction through an adversarial experiment before analyzing the guarantees of each authentication mode.

\paragraph{Adversarial experiment and exposure}
For each mode \(M\in\{\mathsf{ID},\mathsf{Bearer}\}\), consider an experiment \(\mathsf{Exp}^{M}_{\mathcal A}(\lambda)\) with trusted issuer material, honest holders, and authenticated identity-to-key bindings where applicable.
The challenger maintains a time-ordered transcript \(\mathsf{Tr}\) of honest issuance and extension events, disclosure and corruption responses, and signing keys initially controlled by the adversary.
Each event records the authenticated derivation prefixes generated by honest participants and the signing or continuation capabilities exposed to the adversary at that time.

The oracle \(\mathcal{O}_{\mathsf{Issue}}\) issues a root token to an honest holder, while \(\mathcal{O}_{\mathsf{Extend}}\) authenticates an adversarially chosen, well-formed successor state through an authorized honest holder.
Both oracles record the resulting prefixes and provide references to the generated tokens.
The oracle \(\mathcal{O}_{\mathsf{Disclose}}\) returns a verifier-facing presentation containing a referenced token and selected openings.
The oracle \(\mathcal{O}_{\mathsf{Corrupt}}\) exposes the token, openings, and signing or continuation material retained by a chosen holder.
Any complete bearer token observed by the adversary, including one received in a presentation, exposes its terminal SchoCo response scalar and the capability to extend that prefix.

Let \(t_{\mathrm{out}}\) denote the adversary's final output event and \(\mathsf{Tr}_{<t_{\mathrm{out}}}\) the preceding transcript.
Honest prefixes are recorded when their issuance or extension oracles return, while adversarially constructed prefixes are evaluated at the final output.
The relation \(\mathsf{Derive}_{\mathsf{Tr}_{<t_{\mathrm{out}}}}\) contains previously recorded honest prefixes and is closed under well-formed extensions enabled by signing keys initially controlled by the adversary or capabilities exposed before the final output.
In identity-bound mode, distinct valid signatures on the same canonical prefix message under the same verification key do not constitute distinct authentication events.
If an alternative signature is embedded as a backward link, the resulting successor prefix has a different canonical message and must still be authenticated by its designated principal.
The adversary wins if its submitted token is accepted and contains a first prefix not accounted for by this relation.

In identity-bound mode, a non-derivable prefix requires authentication under the uncompromised issuer key or a designated principal's signing key that was not exposed.
In bearer mode, a fresh extension is protected relative to its specific authenticated predecessor transcript, provided the corresponding continuation scalar was not exposed and the extension was not authenticated by an honest oracle.
Exposure of an earlier bearer capability permits derivations from that earlier prefix, including forks, but does not itself expose continuation material for a different honest successor prefix.
The experiment concerns derivation authenticity, not whether an authenticated successor satisfies the verifier's authorization policy.

\paragraph{Identity-bound mode}
The root \(P_0\) is authenticated by the \ac{AS}.
For each \(i>0\), the authenticated metadata of the predecessor node designates the principal authorized to authenticate the next extension.
The verifier resolves this designation through trusted identity infrastructure and verifies the signature on \(m_i\) using the resulting verification key.

\begin{theorem}[Identity-bound derivation authenticity]
\label{thm:id-authenticity}
Assume that \(\Sigma\) is \ac{EUF-CMA} secure, that \(\mathsf{ser}\) is injective over well-formed \ac{SACT} objects, and that identity-to-key bindings returned by the trusted resolver are authentic.
Except with negligible probability, every accepted identity-bound derivation has a root prefix signed by the uncompromised \ac{AS}.
Furthermore, every accepted extension attributed to a principal whose signing key remains uncompromised must correspond to a prefix message signed by that principal.
\end{theorem}

\begin{proof}[Proof sketch]
An accepted token contains a valid issuer signature on the canonical root message \(m_0\).
If this message was not signed by the \ac{AS}, the accepted signature constitutes an \ac{EUF-CMA} forgery under the issuer's verification key.

For each \(j>0\), the authenticated predecessor fixes \(\meta_{j-1}\), including the audience designation for the next extension.
The verifier resolves the corresponding verification key through trusted identity infrastructure and verifies the signature on
\[
m_j=\mathsf{ser}(\mathsf{hdr},P_j)
\]
using that key.
If the corresponding signing key remains uncompromised, acceptance of a prefix message not previously signed by that principal yields an \ac{EUF-CMA} forgery.
For polynomially many principals, a reduction can guess the targeted uncompromised key with a polynomial loss.
Injectivity of \(\mathsf{ser}\) prevents a signature on one well-formed prefix from being interpreted as authentication of another.
\end{proof}

This guarantee establishes authenticated identity continuity, not the semantic validity of successor states.
A correctly authenticated extender may still introduce permissions that cannot be exercised because they lack a valid attenuating lineage.

\paragraph{Bearer mode}
At depth \(i\), the terminal SchoCo aggregate signature contains the response scalar used to extend the authenticated sequence with the next canonical message.
Possession of \(T_i\) therefore enables further extensions using the terminal response scalar \(s_{i+1}\).
However, \(T_i\) does not expose its predecessors' response scalars and thus does not itself enable extensions from an earlier token \(T_j\), for \(j<i\).
Forking remains possible if the continuation material of an earlier token was separately obtained or retained.
Extensions produced from bearer tokens actually obtained by an adversary are not considered cryptographic forgeries.

\begin{theorem}[Bearer-mode authenticated-prefix integrity]
\label{thm:bearer-authenticity}
Assume that SchoCo is CK-SAEUF-CMA secure in the random-oracle model and that \(\mathsf{ser}\) is injective over well-formed \ac{SACT} objects.
Under the CK-SAEUF-CMA security assumption, a \ac{PPT} adversary has only negligible probability of producing an accepted bearer-mode token containing a canonical prefix message that is neither oracle-authenticated nor derivable from previously exposed continuation capabilities, at a slot associated with its specific authenticated predecessor transcript.
\end{theorem}

\begin{proof}[Proof sketch]
A bearer token \(T_k\) carries a terminal SchoCo aggregate authenticating the ordered sequence of canonical messages \((m_0,\ldots,m_k)\).
The verifier reconstructs these messages from the derivation path and validates the aggregate under the issuer's verification key.

Each prefix \(P_j\) corresponds to message \(m_j=\mathsf{ser}(\mathsf{hdr},P_j)\) at SchoCo slot \(j+1\), as specified in~\ref{subsec:schoco-primitive}.
An accepted aggregate containing a canonical prefix message that was neither authenticated by an honest oracle nor derivable from exposed predecessor capabilities constitutes a fresh-message forgery relative to the corresponding SchoCo predecessor transcript.
Such a forgery has negligible probability under the assumed security of SchoCo.
Injectivity of \(\mathsf{ser}\) prevents an authenticated message from being reinterpreted as a different well-formed prefix.
\end{proof}

The theorem establishes fresh-prefix integrity at protected SchoCo slots, not that every accepted extension was produced by an honest holder.
A party obtaining a valid bearer token may extend it without violating this guarantee.

\subsection{Presentation Binding}
\label{subsec:presentation-binding}

Presentation binding requires every state entry accepted by the verifier to match the commitment \(c_i\) authenticated in its corresponding node \(n_i\).
As described in Section~\ref{subsec:presentation-validation}, complete presentations establish this binding by reconstructing the commitment from all entries and salts, while selective presentations verify disclosed entries through Merkle inclusion evidence.

\begin{theorem}[Presentation binding]
\label{thm:presentation-binding}
Assume collision and second-preimage resistance of \(H\), injective canonical encoding, distinct domain separation for leaf and internal-node hashes, and an ordered Merkle-tree construction with authenticated entry counts and unambiguous verification of inclusion evidence.
For a commitment \(c_i\) contained in an authenticated \ac{SACT} node, a PPT adversary has only negligible probability of causing the verifier to accept, under either presentation profile, an entry at position \((i,j)\) whose contents differ from those committed at that position.
\end{theorem}

\begin{proof}[Proof sketch]
The verifier checks each disclosed entry against its position and the Merkle-tree structure determined by the authenticated entry count \(q_i\).
A complete presentation reconstructs \(c_i\) from all entries, whereas a selective presentation verifies the corresponding Merkle inclusion evidence against the authenticated commitment.
Accepting different contents at the same committed position would require a collision in the leaf hashing or Merkle-tree computation, contradicting the assumed hash properties.
\end{proof}

Presentation binding establishes consistency with the authenticated commitment, not the validity of the committed authorization state.
An authorized extender may therefore commit permissions that cannot be exercised under the verifier's authorization policy.

Selective presentation proves inclusion of disclosed entries, but not the absence of undisclosed entries or the well-formedness of hidden state information.
The verifier must therefore obtain sufficient evidence to evaluate its authorization policies.

\subsection{Authorization over Partial Views}
\label{subsec:authorization-partial-views}

Under the permission-lineage model, a verifier authorizes a request using authenticated entries disclosed from the states along the derivation, without requiring complete successor states.
It must establish a continuous permission lineage \(p_0,\ldots,p_k\), with one authenticated permission from each consecutive state, beginning at the \ac{AS}-authenticated root.
The transition predicate \(\mathcal{R}_V\) checks that each successor preserves or restricts its predecessor's authority, while \(\mathcal{U}_V\) checks that the final permission authorizes the request.
The same authenticated intermediate permission must participate in both adjacent comparisons.

Each selected permission must be disclosed with all its local restrictions and interpreted consistently under the verifier's trusted policy, independently of undisclosed entries.
All disclosed entries must be unambiguously decoded and satisfy the applicable structural requirements.
Mandatory contextual and protocol conditions are determined by the verifier's trusted policy.
Authenticated metadata may provide relevant inputs but cannot waive these requirements.
The verifier must obtain and validate the required evidence at every applicable state, rejecting requests when it is missing or invalid.
Context may constrain the exercise of a permission but cannot expand its authority.

\begin{theorem}[Authorization containment under verified permission lineages]
\label{thm:permission-lineage-soundness}
Assume derivation authenticity and presentation binding.
Assume permissions are independent positive grants containing all local restrictions, whose authority is interpreted consistently under the verifier's trusted policy without relying on undisclosed entries, and that the attenuation relation enforces authority containment.
If the verifier accepts a request only after validating a continuous permission lineage, confirming that the final permission authorizes the request, and enforcing all mandatory contextual and protocol checks required by its policy, then, except with negligible probability, the request is permitted by an \ac{AS}-authenticated root permission and passes those checks.
\end{theorem}

\begin{proof}[Proof sketch]
Derivation authenticity establishes an authenticated sequence rooted at the \ac{AS}, while presentation binding ensures that each selected permission matches its corresponding state commitment, except with negligible probability.
The verifier checks that the final permission authorizes the request and that each permission in the lineage preserves or restricts its predecessor's authority.
By successive application of the attenuation relation, the request must also be permitted by the initial permission committed in the \ac{AS}-authenticated root.
The verifier separately enforces all mandatory contextual and protocol checks, which cannot grant authority beyond the permission lineage.
\end{proof}

This guarantee concerns the authority exercised by the selected lineage, not global attenuation or well-formedness of the complete states.
Unrelated permissions may remain hidden in any state, even if they lack valid ancestry.
Disclosed entries must nevertheless be well formed; revealing a malformed entry that was previously hidden may cause a presentation to be rejected.
Policies requiring state-wide validity or information about undisclosed entries must obtain sufficient additional evidence or reject the request.
Authentication binds contextual claims to their committed states but does not establish the truth or trustworthiness of assertions supplied by untrusted sources.

Consider an issuer-authenticated initial state containing two independent positive permissions: permission to read repository $R$ and permission to publish artifacts in project $P$.
A successor state introduces a permission restricted to publishing artifact $A42$.
Under the permission-lineage model, the verifier can authorize publication of $A42$ by authenticating the initial publication permission and its attenuated successor, checking the transition relation, and validating the required contextual conditions.
The unrelated repository-reading permission may remain undisclosed in the initial state, as may unrelated permissions in the successor state.

Now consider an alternative authorization profile in which an undisclosed entry imposes an additional restriction on publication, such as a time limit or a mandatory contextual condition.
If the verifier examines only the positive publication permission, the disclosed evidence is insufficient: the hidden restriction could change the authorization decision.
The verifier must therefore obtain and validate the relevant restriction or equivalent evidence, or reject the request.
This illustrates that Merkle inclusion proofs establish the integrity of disclosed entries, whereas authorization soundness additionally depends on the completeness of the evidence required by the verifier's trusted policy.

Selective presentation omits unopened values and their salts.
Under the salted-commitment hiding assumption of Section~\ref{sec:definitions}, independently generated secret salts protect undisclosed values from recovery through their commitments.
This protection is subject to the information leakage and confidentiality limitations described in the threat model.

\subsection{Revocation, Replay, and Compromise}
\label{subsec:security-scope}

\paragraph{Revocation}
Revocation is external to the authenticated derivation.
A deployment requiring revocation may use fresh issuer-authenticated status information, such as a signed revocation list or an authenticated set supporting non-membership proofs for revoked root identifiers \(tid_0\).
A verifier can enforce a local freshness bound \(\tau\) and reject tokens whose root identifiers are revoked.
Revoking \(tid_0\) invalidates the entire derivation rooted at that identifier, but does not revoke individual descendants separately.
This provides bounded-staleness rather than instantaneous revocation: reducing \(\tau\) narrows the stale-acceptance window but requires fresher status information.

\paragraph{Replay and compromise}
Replay of a valid token or presentation is not a cryptographic forgery, and \ac{SACT} does not provide request-bound replay protection.
Deployments requiring replay prevention must enforce freshness through external mechanisms, such as nonces or request-bound proof of possession.
The reported experiments do not evaluate these mechanisms.
Identity-bound signatures authenticate extensions but do not, by themselves, establish proof of possession of the signing key when a request is presented.
Deployments requiring request-bound proof of possession must provide it separately.

In bearer mode, presenting a token also exposes its continuation capability to the verifier, allowing it to derive further extensions.
Deployments that must prevent verifier-side continuation require additional restrictions or a separate presentation mechanism.

Compromise of an identity signing key enables extensions under the corresponding identity, while possession of a valid bearer token enables its further extension.
Compromise of the \ac{AS} invalidates the trust anchor assumed throughout the analysis.

\paragraph{Scope of security evidence} The security evidence in this work has three distinct scopes.
First, Theorems~6.1--6.4 establish assumption-dependent guarantees for derivation authenticity, presentation binding, and authorization containment under verifier-defined policies.
These guarantees depend on the stated cryptographic assumptions, trusted key bindings, and policy conditions.

Second, the experiments in Section~8.4 evaluate authorization enforcement for the specified AppWorld policies and workloads.
They demonstrate acceptance of authorized executions and rejection of tested out-of-scope requests, but do not constitute exhaustive adversarial testing of the cryptographic construction.

Third, deployment-level issues, including replay, revocation freshness, the consequences of credential compromise, and the transfer of disclosure material between independent holders, are discussed analytically but not evaluated in dedicated deployment experiments.
Their handling depends on the deployment assumptions and external mechanisms identified above.

\section{Implementation}
\label{sec:implementation}

The Go prototype implements \ac{SACT} issuance, extension, presentation, and validation, with authorization enforced before protected operations are dispatched.
It supports an optional \ac{MCP} authorization callback and a local adapter for integrating \ac{SACT} with AppWorld.
The implementation, benchmark configurations, and reproduction scripts are available at \url{https://github.com/marques-ma/artifacts}.

\subsection{Prototype and Validation}
\label{subsec:prototype}

Authorization states are canonically encoded and committed using the Merkle construction of Section~\ref{subsec:presentation-validation}.
State entries and salts are retained separately from the authenticated token so that holders can construct complete or selective presentations without modifying its commitments.
The implementation constructs each Merkle tree once and reuses intermediate hashes to generate authentication proofs for disclosed entries.
Independent Merkle paths are used by default, while an optional compact encoding supports multiproofs that share authentication nodes across disclosed entries.
Compact validation checks proof structure and entry positions before reconstructing the authenticated commitment.

In the AppWorld delegation experiment, the trusted adapter retains the complete state openings and constructs request-specific selective presentations from this material.
The experiment does not implement a separate protocol for transferring disclosure material between independent holders.

Identity-bound extensions use ECDSA over NIST P-256, with keys resolved from the audience designation authenticated in the predecessor node.
The issuer root is checked against a configured \ac{AS} trust anchor, and keys supplied within a token are not accepted as independent trust anchors.
Bearer extensions use SchoCo, with the issuer-created root authenticated against configured trust material.

Validation checks token structure and derivation authentication before verifying the presented state evidence.
Verified state openings and their authenticated node payloads are passed to the configured policy callbacks: \(\mathcal{R}_V\) evaluates selected permissions in adjacent state views, while \(\mathcal{U}_V\) evaluates the final permission and applicable contextual conditions against the concrete request.
The configured policy must enforce a continuous permission lineage, using the same authenticated intermediate permission across adjacent comparisons.
Malformed disclosed entries and missing required evidence cause rejection.
Revocation status, when enabled, is checked before authorization-policy evaluation.
The cryptographic construction authenticates the supplied state information; the callbacks determine whether the permission lineage and request satisfy the authorization policy.

\subsection{AppWorld Authorization Integration}
\label{subsec:appworld-adapter}

\begin{figure*}[t]
    \centering
    \includegraphics[width=\textwidth]{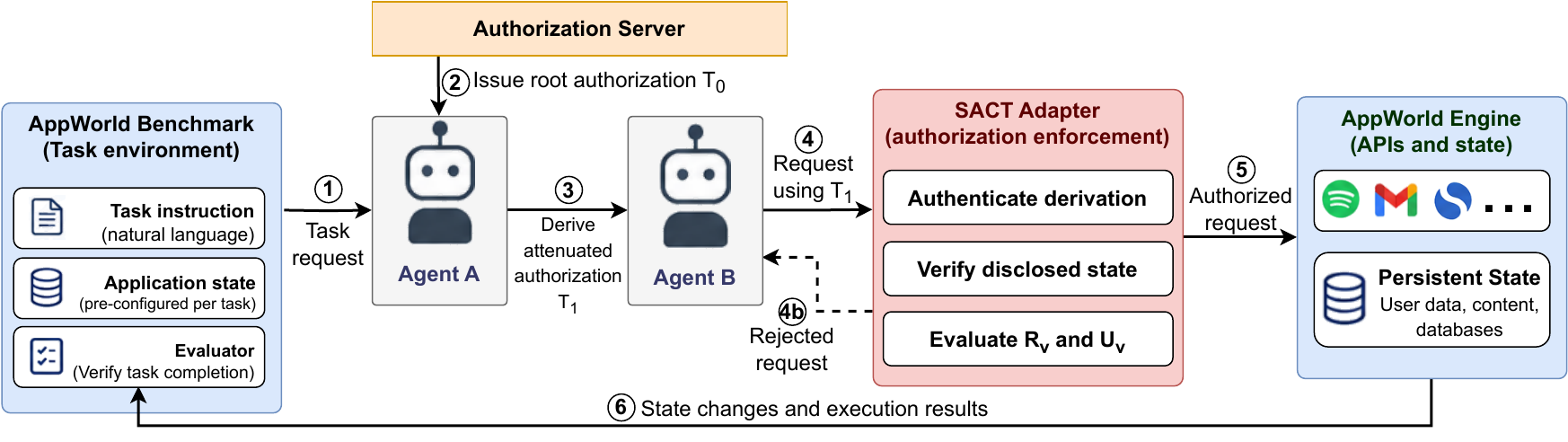}
    \caption{\ac{SACT} integration with AppWorld. Agent~A uses an issuer-authenticated root authorization and derives a successor for Agent~B using information produced during execution. The authorization adapter authenticates the derivation, verifies disclosed state entries, and evaluates the configured authorization policies before forwarding accepted requests to the AppWorld APIs.}
    \label{fig:implementation-architecture}
\end{figure*}

The AppWorld adapter mediates local API calls without modifying application implementations or task evaluators.
Runtime delegation uses principal-specific API wrappers; the broader task and mutation experiments intercept \texttt{Requester.request()}.
All paths use the same \ac{SACT} validation core and forward only accepted requests.
The evaluated AppWorld executions do not use the \ac{MCP} transport.

Figure~\ref{fig:implementation-architecture} illustrates the delegation and enforcement flow through the adapter.
The evaluated policy represents authority through a context entry and permission entries labeled by application and operation.
Permissions constrain arguments through exact values, finite sets, numeric intervals, list constraints, or explicit wildcards; operations without an authenticated permission are denied.
The profile treats permissions as independent positive grants, with all applicable argument constraints encoded in each permission.
Required contextual information is disclosed and validated at each applicable state.
Authorization decisions do not depend on restrictions in undisclosed entries.

For each request, the policy selects the corresponding permission entry by application and operation across the authenticated states.
The transition relation \(\mathcal{R}_V\) checks that each selected successor permission preserves or restricts its predecessor's authority, including its permitted argument domain.
The same authenticated intermediate permission is used in both adjacent comparisons, establishing a continuous lineage from the \ac{AS}-issued root.
The invocation predicate \(\mathcal{U}_V\) checks the concrete request against the final permission and required contextual conditions.
Unrelated permissions may remain undisclosed in any state, including successors, without affecting authorization through a valid lineage.

\section{Evaluation}
\label{sec:evaluation}

We evaluate authorization-evolution costs, selective-presentation scaling, and authorization enforcement in agentic workflows.

\subsection{Experimental Setup}
\label{subsec:evaluation-setup}

The native benchmarks compare \ac{SACT}'s identity-bound and SchoCo-based bearer modes, Biscuit, \ac{AS}-reissued ES256 JWTs, and flat Delegate SD-JWT under an adapted WG-00 research profile~\cite{delegate-sd-jwt:2026,equs-credentials-sdk:2026}.
All mechanisms authorize equivalent requests but differ in semantics: \ac{SACT} validates continuous permission lineages, Biscuit enforces accumulated restrictions through append-only blocks and Datalog policies, and JWT relies on \ac{AS} reissuance.
Delegate SD-JWT supports offline delegation with selective disclosure; the evaluated flat profile is a research adaptation rather than a general conformance implementation.

\begin{table}[t]
\centering
\caption{Scope and limitations of the native benchmark comparisons.}
\label{tab:benchmark_equivalence}
\footnotesize
\setlength{\tabcolsep}{3pt}
\renewcommand{\arraystretch}{1.12}

\begin{tabularx}{\columnwidth}{@{}
    >{\raggedright\arraybackslash}p{0.24\columnwidth}
    >{\raggedright\arraybackslash}p{0.27\columnwidth}
    >{\raggedright\arraybackslash}X@{}}
\toprule
\textbf{Mechanism} &
\textbf{Measured costs} &
\textbf{Exclusions and limitations} \\
\midrule

SACT Identity &
Issuance, extension, validation, size &
Disclosure material transfer between holders not evaluated. \\

SACT Bearer &
Issuance, extension, validation, size &
Disclosure material transfer between holders not evaluated. \\

Biscuit &
Issuance, extension, validation, size &
Alternative policy encodings not evaluated \\

AS-reissued JWT &
Reissuance, validation, size &
AS communication latency and availability not measured \\

Delegate SD-JWT &
Validation, size &
Adapted research profile; no general conformance or semantic equivalence claim \\

\bottomrule
\end{tabularx}
\end{table}

Table~\ref{tab:benchmark_equivalence} summarizes the scope of the native comparisons.
Presentation size and wire-validation latency are measured for all mechanisms, while issuance and extension costs are reported where evaluated.
The mechanisms enforce equivalent authorization decisions but differ in authorization semantics and cryptographic operations.
Thus, the results characterize implementation level trade-offs rather than identical computational workloads.
Network communication is excluded from all measurements.

We evaluate three comparative workloads: broad grants with two states and 4--128 root permissions; chains of 3, 5, or 9 states with 4, 16, or 64 permissions per state; and depths up to 33 states with one permission per state.
Exercised permissions form valid lineages, while unrelated permissions may remain undisclosed at every state.
Required contextual information is disclosed and validated.

For \ac{SACT} and Delegate SD-JWT, we compare complete and minimal presentations of the same credentials.
Minimal presentations disclose the request-relevant lineage and contextual evidence, while complete presentations disclose all state entries.
The primary \ac{SACT} campaign uses independent Merkle proofs, excluding optional compact multiproofs.
Biscuit retains its accumulated restrictions, while JWT carries the reissued authorization without an offline derivation lineage.
Separate root-only workloads vary total state entries from 4 to 128 or disclose \(k\in\{2,4,8,16,32,64,128\}\) entries from a fixed 128-entry state.
These root-only counts include context, whereas comparative workload widths count permissions.

Benchmarks use Go~1.23.3 on an Intel Core i7-12700H running Debian~12 under WSL2, with \texttt{GOMAXPROCS=1} and affinity to one guest logical CPU.
The primary campaign comprises 838 latency series and 203 presentation-size series, each with 20 process-level repetitions.
Each repetition includes at least 100~ms of warm-up and 500~ms of measurement, with balanced execution order.
We report median serialized sizes and latency medians from ten reverse-order paired blocks within each series.
Comparisons across mechanisms are not statistically paired.

Sizes include the complete serialized JSON envelope and authentication evidence.
\texttt{AuthorizeWire} measures decoding, cryptographic verification, disclosure validation, and authorization-policy evaluation, excluding network and application execution.
Verifier configuration is prepared in advance, authorization results are not cached, revocation is disabled, and Biscuit uses a 50-ms Datalog execution limit per world.
Construction timings exclude key generation and transfer of retained disclosure material between holders.

\subsection{Issuance, Extension, and Validation Costs}
\label{subsec:cost-scaling}

Table~\ref{tab:native-comparison} reports presentation size and wire-validation latency for the broad and chain workloads.
In the table, ID and Bearer denote the identity-bound and SchoCo-based bearer modes of \ac{SACT}, respectively. Delegate denotes flat Delegate SD-JWT, while sel./full indicate selective/complete presentations.

The latency comparisons are descriptive rather than inferential.
Although all mechanisms were evaluated in the same execution environment, their authorization semantics and cryptographic operations differ, and measurements across mechanisms were not statistically paired.
Consequently, ratios between reported medians characterize the observed implementation-level costs but do not establish statistically significant performance differences.
The variability and temporal effects observed during benchmarking are discussed in Section~8.5.

\begin{table}[!tbp]
    \centering
    \caption{Serialized presentation size (B) and median wire-validation latency ($\mu$s) for broad (two states, 128 root permissions) and chain (nine states, 64 permissions per state) workloads.}
    \label{tab:native-comparison}
    \footnotesize
    \setlength{\tabcolsep}{1pt}
    \renewcommand{\arraystretch}{1.08}
    \begin{tabular}{@{}lrrrr@{}}
        \toprule
        & \multicolumn{2}{c}{Broad} & \multicolumn{2}{c}{Chain} \\
        \cmidrule(lr){2-3} \cmidrule(l){4-5}
        Mechanism & Size & Time & Size & Time \\
        \midrule
        SACT ID (sel.)     & 2,843  & 276.1   & 15,163  & 1,374.8 \\
        SACT ID (full)     & 32,692 & 2,716.8 & 146,063 & 16,880.5 \\
        SACT Bearer (sel.) & 2,666  & 239.7   & 14,128  & 1,168.9 \\
        SACT Bearer (full) & 32,515 & 2,675.3 & 145,028 & 16,474.2 \\
        \addlinespace[2pt]
        Delegate (sel.)    & 10,044 & 193.8   & 45,690  & 897.4 \\
        Delegate (full)    & 36,333 & 599.8   & 163,059 & 2,715.2 \\
        \addlinespace[2pt]
        Biscuit            & 9,648  & 740.2   & 34,292  & 3,414.3 \\
        JWT (reissued)     & 700    & 135.3   & 8,787   & 1,841.2 \\
        \bottomrule
    \end{tabular}
\end{table}

For broad grants, root issuance takes \(327.3\,\mu s\) in Identity mode and \(333.2\,\mu s\) in Bearer mode, while one extension takes \(92.4\,\mu s\) and \(108.3\,\mu s\), respectively.
JWT reissuance takes \(3.399\)~ms, excluding network communication.
These operations have mechanism-specific boundaries and are not equivalent end-to-end delegation procedures.

In the nine-state workload, Delegate SD-JWT validates faster than selective \ac{SACT}, while Biscuit takes longer.
JWT validation takes \(1.841\)~ms, but its eight authorization changes require approximately \(15.5\)~ms of cumulative \ac{AS}-side processing, excluding communication.
Offline derivation avoids repeated issuer interaction at the cost of retaining and validating authenticated history.

\subsection{Selective Presentation Costs}
\label{subsec:selective-presentation-costs}

We examine disclosure savings across states and the overhead of opening additional entries.

\begin{figure*}[t]
    \centering
    \includegraphics[width=\textwidth]{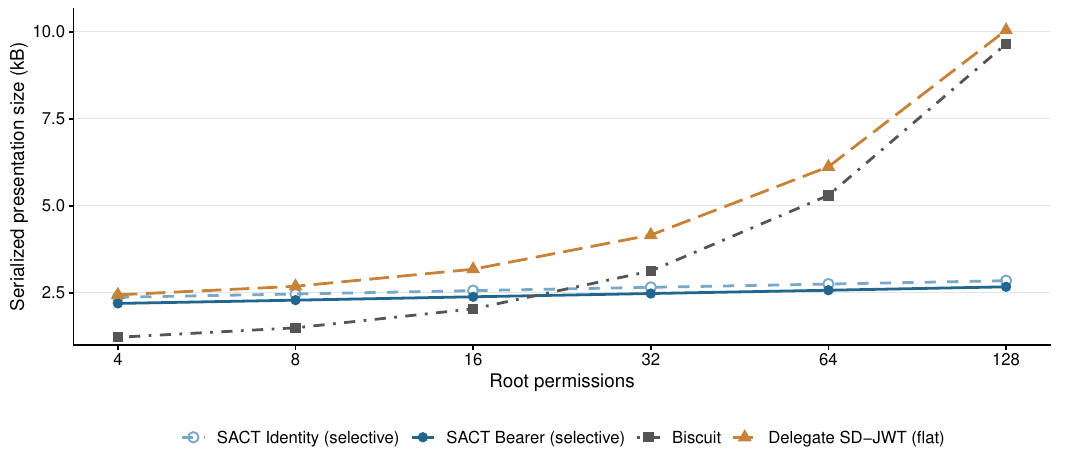}
    \caption{Presentation size versus root permissions: selective \ac{SACT}, Biscuit, and flat Delegate SD-JWT.}
    \label{fig:broad-grant-delegation}
\end{figure*}

\paragraph{Delegation from broad grants}
Figure~\ref{fig:broad-grant-delegation} compares presentation sizes as root permissions increase.
Selective \ac{SACT} discloses one request-relevant permission and required context from each state; Biscuit retains accumulated authority information, and flat Delegate SD-JWT retains digests for undisclosed entries.

Biscuit produces smaller presentations than \ac{SACT} Identity up to 16 root permissions, while \ac{SACT} becomes smaller from 32 onward.
At 128 permissions, selective Identity occupies \(2{,}843\)~bytes, compared with \(9{,}648\) for Biscuit and \(10{,}044\) for flat Delegate SD-JWT.
\ac{SACT} Bearer occupies \(2{,}666\)~bytes.
These size savings do not imply lower validation latency than every baseline.

\begin{figure*}[t]
    \centering
    \includegraphics[width=\textwidth]{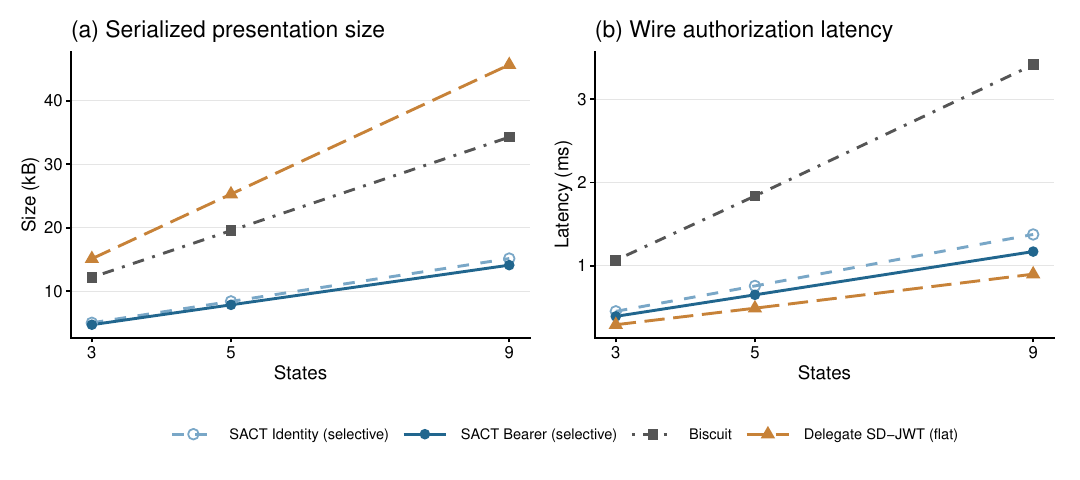}
    \caption{Presentation size and median wire-authorization latency across 3, 5, and 9 states with 64 permissions each. \ac{SACT} discloses one permission and required context per state; Delegate SD-JWT uses minimal disclosure, while Biscuit retains accumulated restrictions.}
    \label{fig:chain-lineage-comparison}
\end{figure*}

\paragraph{Disclosure across multi-state lineages}
Figure~\ref{fig:chain-lineage-comparison} compares presentation size and wire-validation latency across 3, 5, and 9 states, each containing 64 permissions.
For \ac{SACT}, selective presentations disclose one request-relevant permission and the required context from each state, leaving the other 63 permissions hidden.
Delegate SD-JWT uses minimal disclosure, while Biscuit retains its native accumulated restrictions.

Selective \ac{SACT} produces smaller presentations than Biscuit and flat Delegate SD-JWT at every evaluated depth, although Delegate validates faster.
At nine states, selective disclosure reduces transmitted evidence by approximately 90\% relative to complete \ac{SACT} presentations in both authentication modes.

To quantify the relative savings, we define
\begin{equation}
R_{\mathrm{size}} = \left(1-\frac{B_{\mathrm{sel}}}
{B_{\mathrm{full}}}\right)\times 100\%,
\end{equation}
where $B_{\mathrm{sel}}$ and $B_{\mathrm{full}}$ are the serialized sizes of selective and complete presentations of the same credential.

For the broad workload in Table~4, the reductions are 91.3\% for SACT Identity, 91.8\% for SACT Bearer, and 72.4\% for Delegate SD-JWT.
The corresponding reductions for the nine-state chain are 89.6\%, 90.3\%, and 72.0\%, respectively.
These percentages quantify serialized-byte savings rather than the fraction of claims disclosed.
Since the mechanisms represent authorization information and cryptographic evidence differently, they should not be interpreted as equivalent claim-disclosure ratios.

\paragraph{Disclosure scaling}
Selective disclosure may exceed complete presentation size.
In root-only Identity tokens with 128 entries, disclosing 32 or 64 entries requires \(18.9\) or \(37.4\)~kB, respectively, against \(31.5\)~kB for a complete presentation.
Opening all 128 entries individually increases selective presentation size to \(74.4\)~kB.

Latency crosses over later: at 64 disclosed entries, selective validation takes \(1.954\)~ms versus \(2.498\)~ms for the complete reference, rising to \(3.795\)~ms at 128 entries.
The complete reference comes from a separate state-scaling workload, so these comparisons are descriptive rather than paired.

Narrow chains exhibit similar overhead.
At 33 states with one permission per state, selective Identity occupies \(36.5\)~kB and validates in \(4.463\)~ms, versus \(30.2\)~kB and \(4.182\)~ms for complete presentation.
With no unrelated permissions to hide, Merkle openings add cost without reducing disclosed information.

\subsection{Authorization in Agentic Workflows}
\label{subsec:agentic-workflows}

AppWorld~\cite{trivedi2024appworld} provides application APIs, persistent state, reference executions, and task-specific evaluators, allowing authorization to be tested against workloads defined independently of \ac{SACT}.
We evaluate runtime-derived delegation in one AppWorld workflow and authorization enforcement in a separate root-only task study.

\paragraph{Runtime-derived delegation}
\label{subsec:runtime-delegation}
AppWorld task \texttt{e3d6c94\_1} creates a playlist from recent classical recommendations.
We divide its reference execution into two stages without changing application operations: Agent~A discovers recommendations and creates the playlist, then derives an authorization for Agent~B using the resulting playlist and song identifiers.
The root authorizes eight application operations, while the successor restricts the second agent's operations and arguments using runtime values.

The adapter validates request-specific permission lineages, disclosing the relevant permission and required context from each state while allowing unrelated permissions to remain hidden.
The updated multi-state regression completed 20 successful sessions and 800 protected invocations, exercising authorization through runtime-derived successors.

\paragraph{Authorization across tasks}
\label{subsec:appworld-breadth}
The separate root-only experiment covers 147 AppWorld train and development tasks, spanning 49 scenarios and 71 APIs across six application interfaces.
Each task receives an identity-bound root grant derived mechanically from its reference calls and schemas, with sufficient operation and typed-argument restrictions.
Replaying tasks from equivalent initial states, with and without authorization mediation, preserves all 7,855 reference invocations, task outcomes, execution traces, and relevant application state.

For rejection testing, 225 fixtures produce 224 valid request mutations with successful positive controls.
Of these, 193 are accepted by AppWorld without \ac{SACT} but rejected by \ac{SACT} before dispatch, without modifying protected state.
The remaining 31 are rejected by the application itself and excluded from the negative authorization count.
These results establish enforcement of the tested policies, not arbitrary application policies or multi-state lineage validation.

\subsection{Discussion}
\label{subsec:evaluation-discussion}

The results expose trade-offs between issuer interaction, accumulated authorization evidence, and selective disclosure.
JWT reissuance avoids carrying offline derivation evidence but requires issuer participation.
Biscuit supports offline attenuation through accumulated constraint intersection, while \ac{SACT} validates permission-specific lineages and hides unrelated entries across states.
Flat Delegate SD-JWT provides a closer functional comparison, but its measured performance applies only to the adapted research profile.
Different authorization semantics and alternative permission encodings, particularly for Biscuit, limit general performance comparisons.

Selective \ac{SACT} reduces transmitted evidence for broad grants and long lineages, but its advantage depends on disclosure density.
Independent Merkle proofs may exceed complete disclosure for dense selections or narrow states.
The prototype supports compact multiproofs, but they are excluded from the primary comparison.
For bounded-size nodes, serialized derivation evidence grows linearly with depth, whereas independently reconstructing and hashing authenticated prefixes incurs quadratic cumulative processing.
Incremental digest chaining could reduce this overhead but was not evaluated.

The wire-validation measurements include decoding, derivation authentication, disclosure verification, and policy evaluation.
These components were not independently instrumented, and no controlled ablation was conducted to isolate their contributions to total latency.
Consequently, the results characterize end-to-end verification costs but do not identify the dominant computational component in each workload.
Component-level profiling and controlled ablations are necessary to quantify the respective contributions of cryptographic authentication, Merkle-proof verification, and policy evaluation.

Median relative latency dispersion is \(3.85\%\), with three series exceeding \(10\%\).
The first five repetitions are typically \(10.4\%\) slower than later ones, indicating an unexplained temporal effect.
All accepted observations were retained, but these effects limit confidence in small performance differences.
Results are therefore descriptive of the measured environment, not precise cross-platform rankings.

Finally, selective disclosure limits what verifiers receive, not what holders possessing opening material can learn, and does not provide unlinkability.
The AppWorld adapter retains complete openings locally; transferring them between independent holders is not evaluated.
Measurements exclude network and application latency and reflect fixed workloads on one WSL2 host.
The agentic experiments cover one runtime-derived workflow and root-only authorization across 147 tasks, without automatic policy inference or distributed deployment costs.

\section{Conclusion and Future Work}
\label{sec:conclusion}

\ac{SACT} introduces a token construction that separates authenticated authorization evolution from the selective disclosure of individual authorization entries across derived states. By combining independently committed authorization states with an issuer-rooted authenticated derivation path, \ac{SACT} enables authorization to evolve locally as runtime information becomes available without requiring repeated issuer interaction.
Request-specific permission-lineage validation establishes authorization containment without requiring global attenuation of successor states, allowing unrelated permissions to remain undisclosed throughout the derivation, subject to verifier-defined policy requirements.
Verifier-defined policies separate authorization decisions from cryptographic authentication, while identity-bound and Bearer modes provide alternative continuation mechanisms.

Native benchmarks show that selective presentation reduces transmitted evidence for broad grants and multi-state derivations.
With 128 root permissions, \ac{SACT} Identity produces a 2.8~kB presentation, compared with 9.6~kB for Biscuit and 10.0~kB for the evaluated flat Delegate SD-JWT profile.
These benefits depend on disclosure density and authorization representation, and do not imply uniformly lower validation costs.
AppWorld experiments demonstrate runtime-derived delegation and preserve authorized executions across 147 root-only tasks, rejecting 193 out-of-scope requests accepted by the underlying applications.

The evaluation covers operation and typed-argument policies in a controlled environment, excluding network, concurrency, and distributed deployment costs.
Future work includes automatic selection of presentation formats, richer authorization policies, finer-grained revocation, authorization structures beyond linear derivations, and evaluation in production \ac{MCP} and \ac{A2A} workflows.

\section*{Acknowledgments}

This work was supported by the São Paulo Research Foundation, FAPESP [2020/09850-0]; Foundation for Research and Innovation of the State of Santa Catarina, FAPESC [4016/2025]; Coordination for the Improvement of Higher Education Personnel, CAPES [88881.125320/2025-01 and Finance Code 001]; and National Council for Scientific and Technological Development, CNPq [grant 307732/2023-1].

\section*{Use of Generative AI and AI-assisted technologies}

During the preparation of this paper, the authors used ChatGPT for language revision and refinement.
After using this tool, the authors reviewed and edited the content as needed, and take full responsibility for the content of the article.

\bibliographystyle{elsarticle-num}
\bibliography{references.bib}

\appendix

\section{Mapping SACT Prefixes to SchoCo Slots}
\label{subsec:schoco-primitive}

The bearer mode of \ac{SACT} instantiates derivation authentication using the SchoCo half-aggregate signature scheme~\cite{schoco:2025}.
This appendix fixes the mapping between \ac{SACT} derivation prefixes and the ordered SchoCo transcript used by the construction.

SchoCo authenticates an ordered sequence of messages with an aggregate signature
\[
\widetilde{\sigma}_n
=
((R_1,\ldots,R_n),s_n),
\]
where \(R_1,\ldots,R_n\) are the ordered Schnorr commitment points and \(s_n\) is the terminal response scalar used when appending the next message.

\ac{SACT} prefixes are indexed from \(0\), whereas SchoCo slots are indexed from \(1\).
Thus, prefix \(P_i\), whose canonical message is
\[
m_i=\mathsf{ser}(\mathsf{hdr},P_i),
\]
is authenticated in SchoCo slot \(i+1\).
A bearer token at depth \(i\) therefore carries
\[
\alpha_i
=
\widetilde{\sigma}_{i+1}
=
((R_1,\ldots,R_{i+1}),s_{i+1}).
\]

When extending \(P_i\), the successor node retains the terminal commitment point of the predecessor aggregate as its backward authentication link,
\[
\ell_{i+1}=R_{i+1}.
\]
The notation \(\alpha_i=\widetilde{\sigma}_{i+1}\) denotes the reconstructed logical aggregate.
In the serialized token, the backward links \((\ell_1,\ldots,\ell_i)\) contain \((R_1,\ldots,R_i)\), while the terminal field carries only \((R_{i+1},s_{i+1})\).
The verifier reconstructs the full aggregate without requiring duplicate commitment points in the token.
After forming \(P_{i+1}\), the holder computes
\[
\alpha_{i+1}
=
\mathsf{Aggregate}(\alpha_i,m_{i+1})
=
((R_1,\ldots,R_{i+2}),s_{i+2}).
\]
Internally, SchoCo uses \(s_{i+1}\) as the signing scalar for this aggregation step.
Hence, the valid bearer token itself contains the capability required to create its next extension.

The security analysis imports SchoCo's CK-SAEUF-CMA security in the random-oracle model~\cite{schoco:2025}.
Under this mapping, a fresh canonical prefix message \(m_j\) at a protected position corresponds to SchoCo target slot \(j+1\), as considered in Theorem~\ref{thm:bearer-authenticity}.

\end{document}